\documentclass[]{aastex701}

\newcommand{\kms}{km~s$^{-1}$}

\graphicspath{{./}{figures/}}

\usepackage{chngcntr}
\usepackage[normalem]{ulem} 
\counterwithout{figure}{section} 
\usepackage{placeins}
\usepackage{wrapfig}

\begin{document}

\title{Self-terminating Solar Flares}

\author[orcid=0000-0001-8585-2349,sname='DENNIS']{Brian R. Dennis}
\affiliation{The Catholic University of America, Washington, DC}
\email[show]{Brian.R.Dennis@nasa.gov}  

\author[orcid=0000-0000-0000-0002,gname=Hugh, sname='Hudson']{Hugh Hudson} 
\altaffiliation{University of California, Berkeley USA}
\affiliation{University of Glasgow, UK}
\email{hughhudson@glasgow.ac.uk}

\author[orcid=0000-0003-4227-6809, gname=Joel,sname=Allred]{Joel C. Allred}
\affiliation{NASA Goddard Space Flight Center, Solar Physics Laboratory, Code 671, Greenbelt, MD 20771}
\email{joel.c.allred@nasa.gov}

\author[0000-0001-8585-2349,sname='Inglis']{Andrew R. Inglis}
\altaffiliation{NASA Goddard Space Flight Center, Solar Physics Laboratory, Code 671, Greenbelt, MD 20771}
\affiliation{The Catholic University of America, Washington, DC}
\email{andrew.inglis@nasa.gov}  

\begin{abstract}

In the standard Neupert Effect, the soft X-ray (SXR) time profile closely matches the time integral of the hard X-ray (HXR) emission, and the SXR emission peaks when the HXR emission ends. However, it has recently been shown that the length of the magnetic loops involved and the time taken for upflowing chromospheric plasma to reach the top of the loop or loops can also be important in determining the relative timing of the different X-ray emissions. This paper is a review of observations of several events that show evidence that a flare can stop itself (“self-terminate”) as a natural consequence of the coupling of energy and plasma between the corona and the chromosphere. We postulate that in these events the electron acceleration process is quenched by the arrival of the relatively high density thermal plasma at the acceleration site, presumed to be at or near the loop top(s).

This concept of self-termination and quenching of particle acceleration could explain the softening of the HXR emission after the peak in Soft-Hard-Soft (SHS) events. It could also provide constraints on the acceleration process, its location and volume to allow access to the upflowing plasma for quenching to take place.

\end{abstract}




\section{Introduction}
\label{Intro}

In many solar flares the rising part of the thermal bremsstrahlung soft X-ray (SXR) time profile matches the time integral of both the microwave gyrosynchrotron and hard X-ray (HXR) nonthermal bremsstrahlung emissions \citep{1968ApJ...153L..59N, 1993SoPh..146..177D}. This effect, named The Neupert Effect by \cite{1991BAAS...23R1064H}, can be most readily explained if the flare energy is released primarily as accelerated electrons and that these electrons produce both the HXR bremsstrahlung and simultaneously heat plasma to SXR emitting temperatures \citep{2005ApJ...621..482V}. The electrons are commonly thought to be accelerated in the corona and propagate along the legs of a magnetic loop or loops down to the chromospheric footpoints, where they produce bremsstrahlung hard X-rays through electron-proton interactions and plasma heating through electron-electron Coulomb collisions. The electron collisional losses rapidly heat the chromospheric plasma and increase the pressure such that the heated plasma is driven up into the same magnetic loop(s) at speeds of typically 200 to 400 \kms\ as measured by blue shifts of EUV spectral lines, e.g., \cite{10.1007/978-3-642-29417-4_10}. This process is conventionally  called chromospheric evaporation \citep{1974SoPh...34..323H}. 
Since the plasma cooling time is much longer than the heating time, the total amount of hot plasma in the loop increases as the time integral of the input energy and hence of the HXR emission. The amount of hot plasma in the loop stops rising and the SXR emission reaches its peak when the energy input from the accelerated electrons stops, corresponding to the end of the HXR emission. This results in the agreement between the SXR light curve and the time integral of the HXR light curve or equivalently between the time derivative of the SXR emission and the HXR light curve. The SXR peak occurs when the HXR emission ends and there is no more plasma heating by the electron beam, and when a hydrodynamic equilibrium has been achieved. \cite{2002A&A...392..699V} describe this in detail and conclude that ``a large fraction of the events reveal a timing behavior that is consistent with the Neupert effect...'' There are certainly events where this is not true but they are not the majority of the events.
Despite some discrepancies, the Neupert Effect is robust enough to provide a useful proxy for hard X-ray emission: the time derivative of the GOES soft X-ray time series.

Many papers have shown that the X-ray observations often agree qualitatively with this simple scenario. The Neupert Effect has even been claimed to exist in a solar-like magnetic reconnection event in the corona of an active galactic nucleus (AGN) \citep{2026arXiv260625636VVardiBeharGuarXiv2026}. However, significant quantitative discrepancies exist in some cases. In the simple Neupert Effect scenario, the increase in the SXR emission should end when the heating by the accelerated electrons ends and hence when the the HXR emission stops. Thus, the time of the peak in the SXR light curve (SXR$_{peak}$) should coincide with the end time of the HXR emission (HXR$_{end}$). \cite{2002A&A...392..699V} studied 1114 flares observed simultaneously in HXRs by the BATSE instrument and in SXRs by GOES and found that about half of the events show SXR$_{peak}$~$\approx$~HXR$_{end}$.  About a quarter of the events show a prolonged increase of the SXR emission beyond the end of the HXR emission indicating ``clear evidence for the presence of an additional energy transport mechanism other than nonthermal electron beams, where the relative contribution is found to vary with the flare importance,'' a conclusion also reached by \cite{1974SoPh...39..155D}.

Several papers have suggested that the footpoint-to-footpoint length (L) of the magnetic loop or loops involved in the flare may influence the durations of the HXR and/or the SXR emissions and the relation between them on hydrodynamical timescales. The relevant loop lengths can most readily be estimated from the separation of the HXR footpoints (D) observed with RHESSI assuming a semicircular shape using the relation 
L~$=~\pi~D/2$. We note that current thinking deviates from the single-loop characterization of a flare, considering instead a slowly-developing multi-loop arcade \citep[e.g.][]{2006ApJ...637..522W}, but these time scales may be longer than the hydrodynamic time scales.

 \cite{2008SoPh..250...53S} analyzed 172 hard X-ray (HXR) peaks in 53 flares observed with both RHESSI and GOES. They find ``the surprising exception'' (as they say) of a ``weak'' correlation between the HXR burst duration and the spherical separation between footpoints, and hence the loop length. Their conclusion is that longer loops produce longer HXR emission, but the evidence is not very strong.

\cite{2006ApJ...652L..61L} claimed that, based on the similarity in the frequency distribution functions of the time difference between the SXR and HXR peak times ($\Delta$t~$=$~t$_{SXR}~-~$t$_{HXR}$) and of loop length for many flares, that $\Delta$t must be dependent on L. They argued that this dependency could be explained by the time taken for the heated plasma to reach the top of the loop with an up-flow velocity determined using the relation

\begin{equation}
V = L/(2~\Delta t). 
\label{Eq: velocity}
\end{equation}

This is in contrast to the more conventional explanation of the Neupert Effect that $\Delta$t is essentially just the duration of the heating by the electron beam. Similar correlations between L and $\Delta$t have been reported by  \cite{2017ApJ...834...56T}, and \cite{2017ApJ...851....4R}.

\cite{2026ApJ...999...27P} made the assumption that $\Delta$t
is the time for the heated plasma to rise to the top of the loop(s). They report the results of the analysis of 96 C, M, and X flares observed in soft X-rays with GOES and in hard X-rays with RHESSI. They found a correlation between $\Delta$t and L derived from the separation of the 25-50 keV foot points imaged with RHESSI and their chromospheric origin confirmed with AIA 1700{-\AA} images. They state that ``...the delay between HXR and SXR peaks can be directly interpreted as the loop filling time required for evaporated plasma to reach its maximum thermal emission.'' They also calculate the velocity of the upflowing plasma using Equation \ref{Eq: velocity}.

The question then becomes why the time between the SXR and HXR peaks should be similar to both the duration of the electron heating and the time taken by the heated plasma to reach the loop top(s). One promising explanation, put forward by \cite{2026RNAAS..10...96DDennisHudsonAllredRNAAS2026}, is that a flare can stop itself (“self-terminate”) as a natural consequence of the coupling of energy and plasma between the corona and the chromosphere. It is assumed that the electron acceleration process is terminated by the arrival of the relatively high density thermal plasma at the acceleration site presumed to be at or near the loop top(s). The flare loop has been conventionally regarded as being decoupled from the acceleration region after the reconnection has ended or has moved to different field lines.  However, \cite{2026RNAAS..10...96DDennisHudsonAllredRNAAS2026} suggest that, at least for flares showing the Neupert effect, the heated chromospheric plasma enters the acceleration region and quenches the acceleration process.  
This would imply stopping (or greatly diminishing) the acceleration of electrons to greater than deka-keV energies and the resultant heating and HXR bremsstrahlung emission.

There are all sorts of caveats to this simple scenario. The SXR peak sometimes comes after the end of the HXRs, suggesting additional direct heating independent of the electron-beam heating. The HXR duration sometimes is very different as you go to higher energies. The SXR decay time after the peak is longer than the predicted plasma cooling time, again suggesting additional direct heating. Of course, it is possible that this relation between $\Delta$t and L is just because there is more available free energy in large active regions that produce long loops and it takes longer to release it. But for events that do follow the standard Neupert effect, this simple scenario is consistent with the observations and is useful as a baseline for understanding what might be going on in more complicated events.
The most important caveat is that none of the X-ray observations discussed above adequately resolve the fine structures, short time scales, and spatial complexities as detected in chromospheric H$\alpha$ or EUV wavelengths \citep[e.g.][]{2025A&A...693A...8T}.

The distinction between thermal and nonthermal emission mechanisms, crucial to understanding the Neupert effect, depends on understanding the thermal differential emission measure (DEM). At what point do the emitting electrons need to depart from a Maxwellian distribution?

\cite{2009RAA.....9.1155L} studied RHESSI events with double X-ray peaks similar to the ``early impulsive events'' reported by \cite{2006ApJ...645L.157SSuiHolmanDennisApJL2006, 2007ApJ...670..862SSuiHolmanDennisApJ2007}. 
Such events provide contrasting emission profiles within a single flare, such as their example flare SOL2002-08-12 (C1.4).
A similar analysis was done by \cite{2022ApJ...936...85SSellersMilliganMcAteerApJ2022} for SOL2014-10-22,
which we analyze in detail below in  Section \ref{sec: SOL2014-10-22T14:02}.

\cite{2009RAA.....9.1155L}  suggest that for some events, ``a modification of the traditional Neupert effect could be necessary by inclusion of a time delay ($\tau$), which might be partly related to the filling of the loop by evaporated material.'' They say that ``$\tau$ is a parameter which may be a comprehensive consequence of some complicated processes, including the filling of the loop by evaporated material.''
Equation \ref{eq:li} describes this situation.

\begin{equation}\label{eq:li}
F_{SXR}(t) \propto \int_{}^{t}F_{HXR}(t_x-\tau)dt_x
\text{ or }
\frac{d}{dt}F_{SXR}(t) \propto F_{HXR}(t - \tau)
\end{equation}

``The time difference seems to be comparable to the moment when the last evaporated material reaches the apex of the loop, where the kinetic energy is transformed into thermal energy. A simple estimation shows that the ratio of the kinetic energy to thermal energy can be as large as 60\% with an assumption of evaporated velocity 500 \kms\ and temperature $2 \times10^7$K.''

If this is the correct interpretation, it is not clear why it would not happen for all events when the upflowing plasma reaches the loop apex and collides with plasma arriving from the other footpoint. Also, while this inclusion of a time delay would make the HXR time profile and SXR time derivative agree more closely, it does not help in ascertaining the cause of this delay in the SXR peak.

Another possible explanation for this time difference between the end of the nonthermal heating and the continued increase in the thermal emission is that there is continued direct heating without any further electron acceleration to nonthermal energies. In this scenario, when the upflowing plasma reaches the loop apex, particle acceleration is quenched by the increase in density but direct heating is still possible and continues into the decay phase of the SXR emission. This is consistent with the idea that direct heating continues even after the SXR peak to explain the relatively slow decay of the SXR emission compared to that expected from direct radiative and conductive cooling of the plasma.

A complete flare model involving both stochastic acceleration and hydrodynamic simulation of upflowing flare plasma was developed by \cite{2009ApJ...702.1553L} and \cite{2015ApJ...813..133R}, and was applied to several flares by \cite{2012AAS...22020419L}. They modify the acceleration process at the loop-top source as the plasma density and temperature increase with the arrival of chromospheric material. They find that the density increases by a factor of 9 for one flare observed by both RHESSI and Hinode. This causes the ratio of the electron plasma frequency to gyro-frequency to increase..." leading to quenching or a reduction in the efficiency of electron acceleration. \cite{2024A&A...684A.171D} also describe an initial effort to treat particle acceleration and flare dynamics self-consistently within an MHD framework. \cite{2026arXiv260710048S} analyzed X-ray and microwave observations of a C2.8 impulsive flare (SOL2023-03-19T02:12) and suggest that the electron ``acceleration efficiency may be directly modulated by the inflow of evaporated chromospheric plasma.''

\section{Reinterpretation}
\label{Reinterp}

\begin{figure}
   \centering\includegraphics[width=0.5\textwidth,
  angle = 0, trim = 0 0 0 0]
 {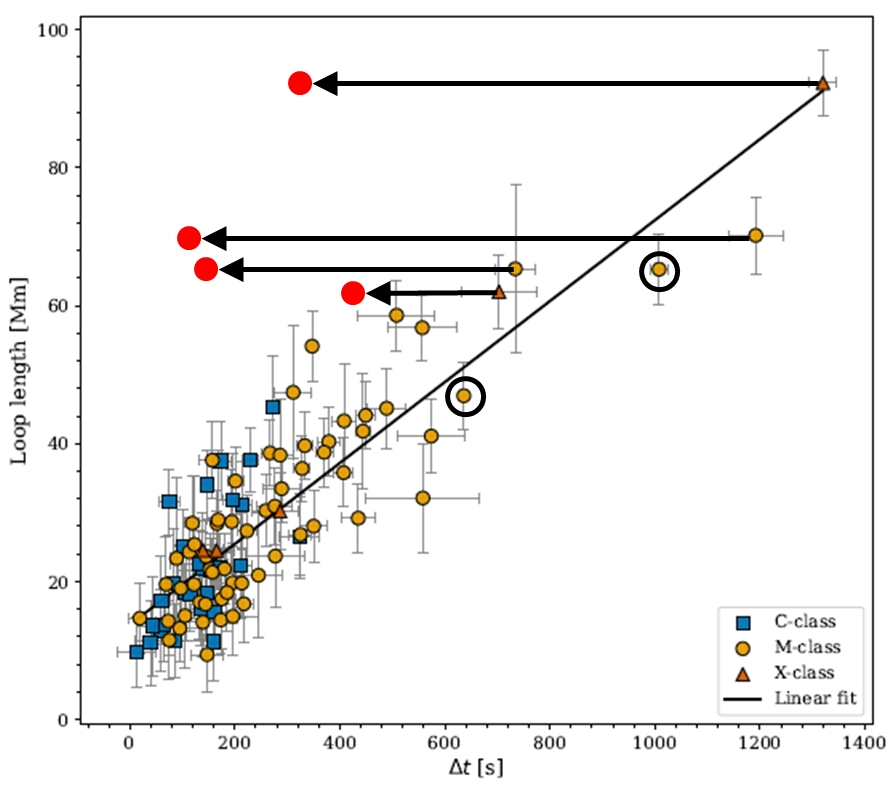}
   \caption{Copy of Figure 4 from \cite{2026ApJ...999...27P} with $\Delta$t for the events with the six largest values changed to the times ($\Delta$t$_1$) listed in Table \ref{tbl:highDt_flares} from the start to the peak of the 25 - 50 keV emission. The two circled points are for events that did not have sufficient RHESSI coverage to allow $\Delta$t to be determined. Note that with the new value for $\Delta$t$_1$, the velocity calculated from Equation \ref{Eq: velocity} for event SOL2014-10-22T14:02 is changed from 35 \kms~to 453 \kms, more in line with the velocities determined from the blueshifts of the Fe XXIV EUV line as reported by \cite{2022ApJ...936...85SSellersMilliganMcAteerApJ2022} (see Section \ref{sec: SOL2014-10-22T14:02}) and with the RADYN simulations (Section \ref{RAYDN}).}
  \label{Fig4revised}
\end{figure}

With this idea of the quenching of particle acceleration in mind, we offer a possible reinterpretation of the events analyzed by \cite{2026ApJ...999...27P} with the longest loop lengths and largest values of $\Delta$t. Figure \ref{Fig4revised} is a copy of their Figure 4 showing the loop length (L) vs. $\Delta$t for all 97 events with our revised estimates ($\Delta$t$_1$) for the six events listed in Table \ref{tbl:highDt_flares}.

\begin{deluxetable}{lRRRRRRRRRR}
\label{tbl:highDt_flares}
\caption{Table from \cite{2026ApJ...999...27P} for flares with the longest values of $\Delta$t. Values of $\Delta$t$_1$, $\Delta$t$_2$ and the velocities derived from them have been added.}
\tablehead{
    \colhead{Flare ID} & 
    \colhead{Class} &
    \colhead{X} &
    \colhead{Y} &
    \colhead{L} &
    \colhead{$\Delta$t} & 
    \colhead{$^a\Delta$t$_1$} &
    \colhead{$^b\Delta$t$_2$} &
    \colhead{V} &
    \colhead{$^c$V$_1$}
   \\
   \colhead{} & 
   \colhead{} &
   \colhead{arcsec} &
   \colhead{arcsec} &
   \colhead{Mm} & 
   \colhead{sec} &
   \colhead{sec} &
   \colhead{sec} &
   \colhead{km s$^{-1}$} &
   \colhead{km s$^{-1}$}
}
\startdata
SOL2014-10-22T14:02 & X1.6 & -180 & -228 & 92/134$^d$ & 1320  & 148 & 212  & 35   & 453 \\
SOL2014-10-22T01:16 & M8.7 & -289 & -260 & 70 & 1192  & 115 & 41   & 59  & 609 \\
SOL2013-04-11T06:55$^e$ & M6.5 & -147 &  216 & 65 & 1008  &   &  & 65 \\
SOL2014-09-28T02:39 & M5.1 &  415 & -343 & 65 &  734  & 147 & 123  & 89  & 445 \\
SOL2014-10-24T21:07 & X3.1 &  307 & -223 & 62 &  703  & 422 & 310  & 88  & 147 \\  
SOL2015-06-22T17:39$^f$ & M6.5 &  144 &  125 & 47 &  636  &  &   & 74  &     \\
\enddata
\tablenotetext{a}{$\Delta$t$_1$ is the time from the start to the peak of the 25 - 50 keV emission - see Figure \ref{fig: SOL2014-10-22-1400to1418}}
\tablenotetext{b}{$\Delta$t$_2$ is the time from the peak to the end of the 50 - 100 keV HXR emission - see Figure \ref{fig: SOL2014-10-22-1400to1418}.}
\tablenotetext{c}{V$_1$ is the velocity of the upflowing plasma calculated using the relation V$_1$ = L x 1000/(2 x $\Delta$t$_1$).}
\tablenotetext{d}{92 Mm is the value of L used by \cite{2026ApJ...999...27P}; 134 Mm is the value of L provided by Sellers (private communication) that we have used in this paper.}
\tablenotetext{e}{RHESSI went into night before the HXR peak of this event.}
\tablenotetext{f}{Neither RHESSI nor GBM coverage for this event was adequate to determine the HXR start, peak or end times.}
\end{deluxetable}

We have been guided in our interpretation of these events by a RADYN simulation of SOL2014-10-22T14:02 (see Section \ref{RAYDN}). It shows that a more realistic time for the chromospheric plasma to reach the top of the loop or loops and potentially begin to quench the particle acceleration, is the time, $\Delta$t$_{1}$, between the start of the nonthermal HXR emission (say in the 25 - 50 keV energy band) and the HXR peak time (see Figure \ref{fig: SOL2014-10-22-1400to1418}). The complete quenching of the particle acceleration takes another few minutes as more heated plasma arrives at the loop top resulting in the gradual decrease to zero of the nonthermal 50 - 100 keV emission in the time $\Delta$t$_{2}$. This is then consistent with the finding by \cite{2022ApJ...936...85SSellersMilliganMcAteerApJ2022} that there was no more particle acceleration to nonthermal energies after the end of the 50 - 100 keV emission at 14:10:32 UT shown in Figure \ref{fig: SOL2014-10-22-1400to1418}. This results in much shorter times as shown in Figure \ref{Fig4revised} than the $\Delta$t times between the 25 - 50 keV HXR peaks and the SXR peaks used by \cite{2022ApJ...936...85SSellersMilliganMcAteerApJ2022}. The shorter times indicate higher velocities calculated using Equation \ref{Eq: velocity} that are more consistent with velocities determined from EUV line blue shifts. This then would decrease $\Delta$t by a factor of three or four. Changing the values of $\Delta$t by similar amounts for four of the highest points in their figure would change the mean plasma up-flow velocity determined from the least-squares fits to all the points to over 100 \kms, i.e. more consistent with values obtained from EUV line blue-shift measurements for similar events \citep{1982SoPh...78..107A}.

Details of SOL2014-10-22T14:02 are given below in Section \ref{sec: SOL2014-10-22T14:02}. The three other events in Table \ref{tbl:highDt_flares} for which RHESSI coverage allows the HXR start, peak, and end times to be determined are described in the Appendices.

\subsection{SOL2014-10-22T14:02}
\label{sec: SOL2014-10-22T14:02}

Note that this X1.6 flare was one of several large X-ray events from Active Region (AR) 12192 that was notable in that no CMEs or SEPs were associated with any of them \citep{2015TESS....140804SSeatonWestTESS2015,2020SoSyR..54..353AAsmaZaffarAnsariSoSyR2020}. 

\begin{figure}
  \centering\includegraphics[width=1.0\textwidth, 
  angle = 0, trim = 100 0 100 0]
  		{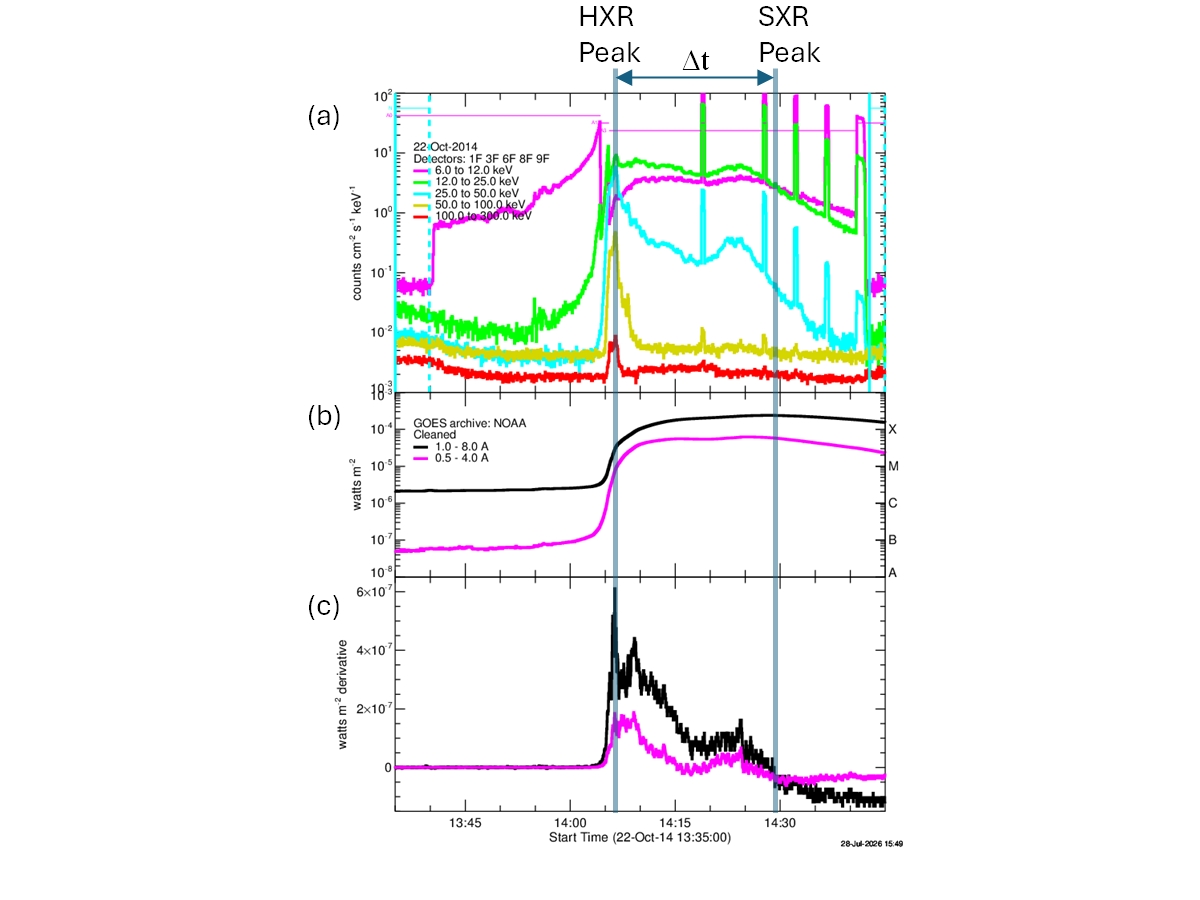}
   \caption{RHESSI and GOES light curves for SOL2014-10-22T14:02 showing the HXR and SXR peak times and the time between them ($\Delta$t) used by \cite{2026ApJ...999...27P}. (a) RHESSI light curves with 4 s time bins in the five indicated energy bins. The attenuator states are indicated by the red horizontal lines at the top of the plot with the resulting step changes in the lower energy count rates. (b) GOES light curves in the two indicated wavelength ranges. (c) The time derivative of the GOES flux in the same two wavelength ranges.}
   \label{fig: SOL2014-10-22-1330to1445}
   \end{figure}

Figure \ref{fig: SOL2014-10-22-1330to1445} shows the RHESSI light curves for five different energy ranges and both the GOES flux and time derivative light curves for SOL2014-10-22T14:02. This event has the longest loop and the largest value of $\Delta$t of all the 97 events analyzed by \cite{2026ApJ...999...27P}. The relevant curves for determining $\Delta$t are the RHESSI 25~-~50~keV count rates shown in cyan and the GOES 1~-~8~\AA\ irradiance (W/$m^2$) as shown in black. They took the HXR peak to be at 14:06:16 UT and the SXR peak to be at 14:28:16 UT, giving $\Delta$t = 1320 s. Clearly, the 25~-~50~keV HXR emission continues after the SXR peak in contradiction to the Neupert Effect. 

Analysis of RHESSI spectral data for this event by \cite{2017ApJ...836..150LLeeImadaWatanabeApJ2017} using a monothermal component plus a power-law nonthermal component showed evidence for nonthermal electrons extending for the full duration of the event from 14:04 to 14:30 UT. \cite{2026ApJ...999...27P} made the same assumption that the 25 - 50 keV emission was nonthermal. However, \cite{2022ApJ...936...85SSellersMilliganMcAteerApJ2022} did a more detailed analysis assuming that the spectrum after $\sim$14:10:32~UT could be fit with a multithermal component with a DEM in the form of a power law in temperature using the multitherm\_pow function in OSPEX \citep{2020ascl.soft07018TTolbertSchwartzascl2020}. Some credence for this analysis can be found from the similar analysis done by \cite{2022ApJ...933..173N} for a different flare. They showed that two or even three temperature components ($\sim$3, $\sim$17, and $\sim$30 MK) were needed to fit the combined spectra from the Miniature X-ray Solar Spectrometer (MinXSS) (0.8 to 12 keV) and RHESSI (10 - 100 keV). \cite{2022ApJ...936...85SSellersMilliganMcAteerApJ2022} concluded that there was no evidence for nonthermal electrons after $\sim$14:10:32~UT. All the emission above 25 keV after that time could be thermal with temperatures extending to as high as 70 MK. Thus, it seems that nonthermal electrons with energies $\gtrsim$50 keV were only present during the first HXR peak lasting for about 360~s from 14:04:00 to 14:10~UT. This is the same as the duration of the 50 - 100 keV emission and is taken as the value for $\Delta$t$_{1} + \Delta$t$_{2}$ in Table \ref{tbl:highDt_flares}. $\Delta$t$_1$ is plotted in Figure \ref{Fig4revised} and results in a velocity (V$_1$) of 453~\kms\ consistent with the 480~\kms\ derived from the measured blue shift and blue wing of the Fe~XXIV EUV line reported by \cite{2022ApJ...936...85SSellersMilliganMcAteerApJ2022}.

Of course, it must be noted that acceptable spectral fits during this later stage of the event after 14:10:32~UT can be made assuming a very steep nonthermal electron power-law function. If that is the case, then continued plasma heating would take place by these lower-energy electrons ($\lesssim$50~keV), quite possibly in different magnetic loops of the arcade than those involved in the earlier impulsive emissions. But then it is difficult to explain how the initial upflowing plasma could inhibit the ability to accelerate electrons to energies above $\sim$50 keV in the later stages of the event.


RHESSI images further indicate the absence of upflowing plasma after $\sim$14:10 UT. During the first peak shown in Figure \ref{Fig-SOL2014-10-22_1404 2 peaks}, three main compact sources are present in the 50 - 100 keV image at the same locations as saturated emission in AIA images at 1600 \r{A}, suggestive of footpoints. During the later stages of the event, Figure \ref{Fig-SOL2014-10-22_1404 AIA} shows that the HXR emission came from different locations extended apparently along the coronal part of a magnetic loop or loops, with little concentration at footpoints. This would be consistent with heating by relatively low energy electrons that stop primarily in the corona without generating any further upflowing chromospheric plasma.

\begin{figure}
    \centering
  \includegraphics
    [width=0.7\textwidth, 
  angle = 0, trim = 0 0 0 0]
  		{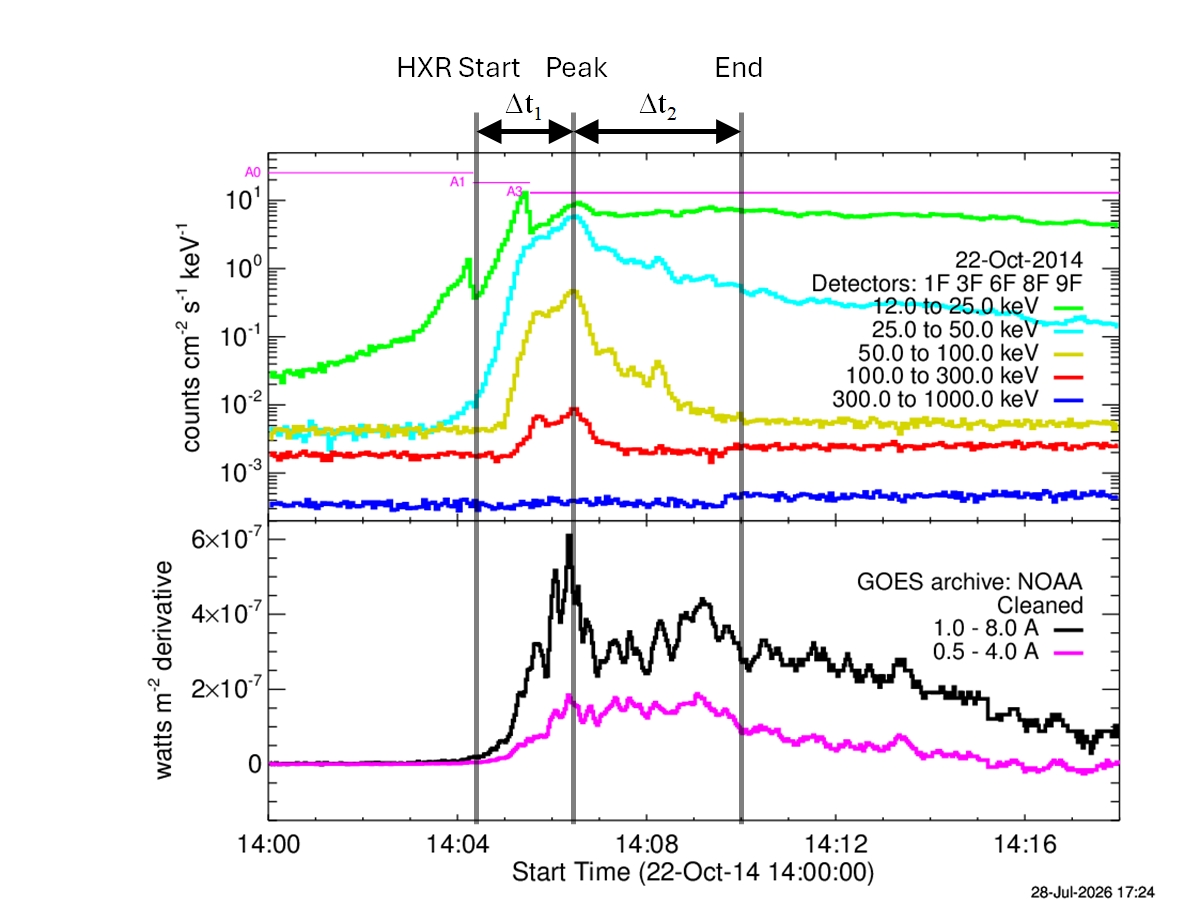}
   \caption{RHESSI light curves and GOES time derivatives for SOL2014-10-22T14:02 showing the definition of $\Delta$t$_1$ and $\Delta$t$_2$ listed in Table \ref{tbl:highDt_flares}.  $\Delta$t$_1$ is the time between the start and peak of the 25-50 keV keV HXR emission, and  $\Delta$t$_2$ is the time between the peak and end of the 50 - 100 keV HXR emission. Note the close agreement between the \textgreater25 keV HXR peak time and the peak in the SXR time derivative at 14:05:40 UT. The secondary peak in the GOES derivative at 14:08:42 corresponds to the end of the 50-100 keV HXR emission but somewhat earlier than when the detection of nonthermal electrons had ceased by 14:10:32 UT as determined by \cite{2022ApJ...936...85SSellersMilliganMcAteerApJ2022}. This second peak in the GOES time derivative curve that is not accompanied by any indication of nonthermal electrons could be the result of the upflowing plasma from the two footpoints colliding at the looptop and losing some of their kinetic energy to produce more plasma heating.} 
  \label{fig: SOL2014-10-22-1400to1418}
\end{figure}

\begin{figure}
    \centering
  \includegraphics[width=0.7\textwidth, 
  angle = 0, trim = 0 0 0 0]
{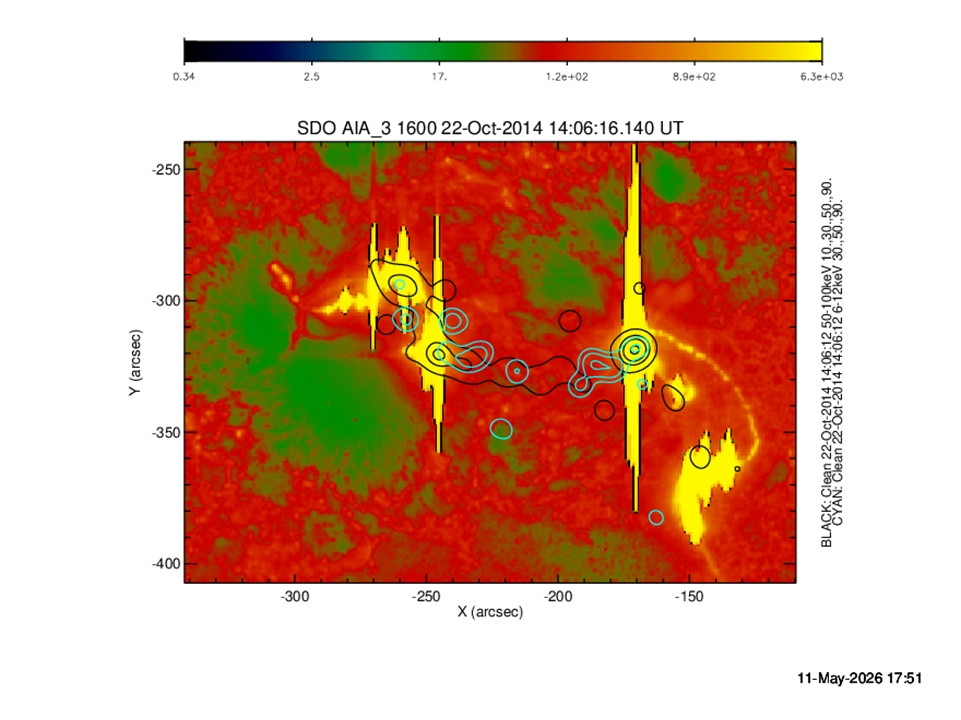}
  \caption{AIA 1600 \r{A}~image during the first HXR peak of SOL2014-10-22T14:02 shown in Figure \ref{fig: SOL2014-10-22-1400to1418} overlaid with contours of contemporaneous RHESSI 6 - 12 keV (cyan) and 25 - 50 keV (black) images. The main loop footpoints are taken to be the two RHESSI sources at the same locations as the origins of the bleeding in the AIA image. The 6 - 12 keV image shows that thermal emission is coming from the full extent of the loop or loops joining these two footpoints.}
  \label{Fig-SOL2014-10-22_1404 2 peaks}
\end{figure}

\begin{figure}
    \centering
  \includegraphics[width=0.7\textwidth, 
  angle = 90, trim = 0 0 0 0]
  {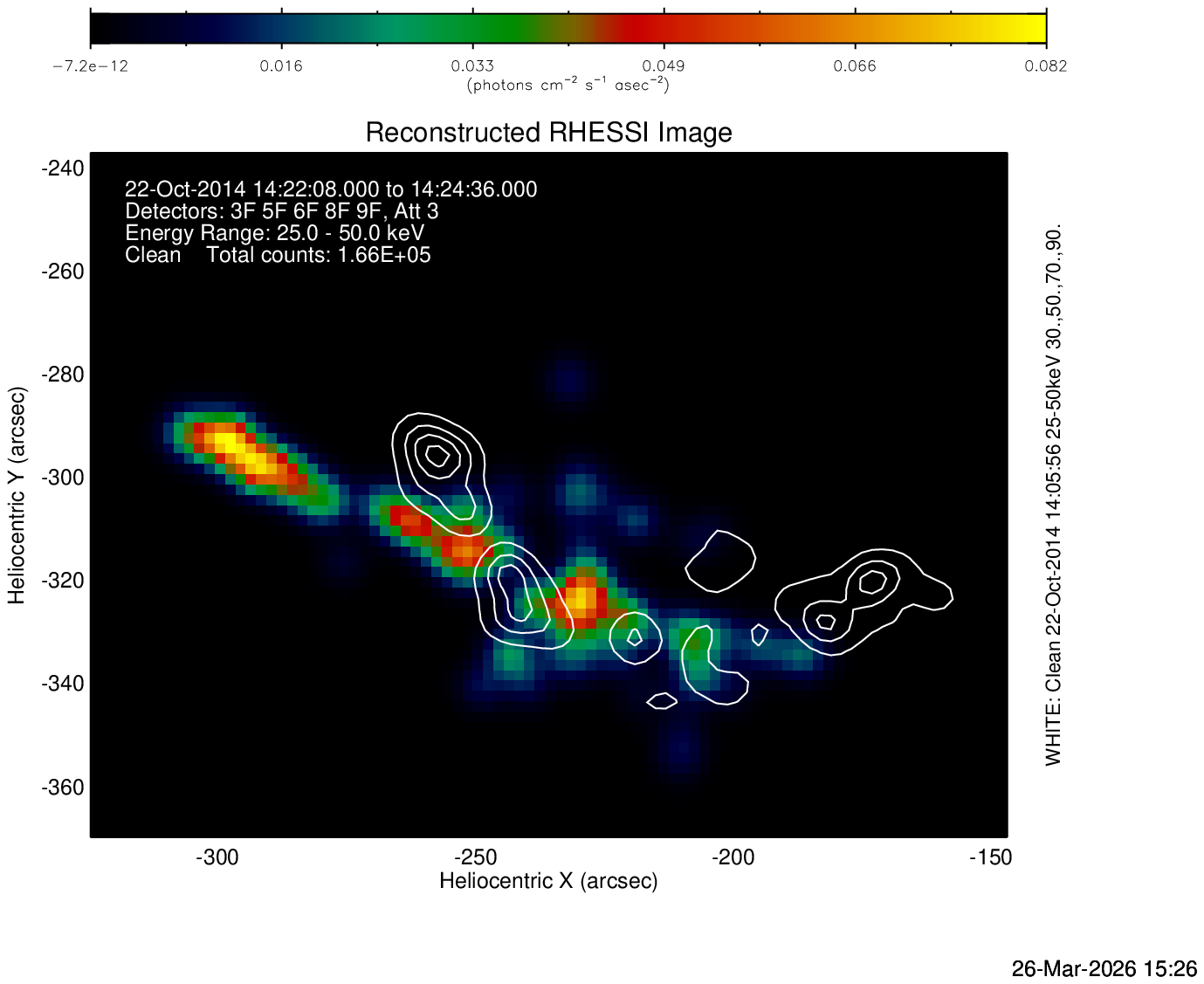}
  \caption{RHESSI 25 - 50 keV CLEAN images made at the times of the two main peaks in the light curves shown in Figure \ref{fig: SOL2014-10-22-1400to1418}. The white contours are for the impulsive peak at 14:06:30~UT. They show two basic footpoints separated by $\sim$100 arcsec. The color-coded image is for the second more gradual peak at 14:23~UT showing emission from a different location extending to the NW.}
  \label{Fig-SOL2014-10-22_1404 AIA}
\end{figure}


An alternate approach to determining when acceleration quenching might take place is suggested by RADYN simulations discussed in Section \ref{RAYDN} below. These simulations show that the chromospheric plasma heated by the nonthermal electrons that are beamed down the two legs of a magnetic loop or loops begins to rise almost instantaneously after the electrons reach the footpoints starting at 14:04:00 UT with the rise of the 25 - 50 keV emission (see Figure \ref{fig: SOL2014-10-22-1400to1418}). The heated plasma travels up the same magnetic field lines at speeds of up to 600 \kms~and begins to arrive at the top of the loop close to the time of the peak in the 50 - 100 keV emission at 14:06:28 UT. We speculate that as more and more plasma reaches the loop top, the effectiveness of the quenching increases, as indicated by the rapid decrease in the 50 - 100 keV emission until 14:10 UT, when it is no longer detected and spectral evidence for any further nonthermal electron emission to these energies ceases. Listed in Table \ref{tbl:highDt_flares} are the relevant times ($\Delta$t$_1$ and $\Delta$t$_2$) for the four \cite{2026ApJ...999...27P} events with the longest loops with RHESSI coverage that allowed the HXR start, peak, and end times to be determined. Also listed are corresponding plasma upflow velocities (V$_1$) calculated by substituting $\Delta$t$_1$ for $\Delta$t in Equation \ref{eq:li}..  

\subsection{RADYN Simulation Results}
\label{RAYDN}

To further explore the thermal and nonthermal aspects of SOL2014-10-22T14:02, we have carried out simulations of the impulsive phase of the event using the RADYN code \citep{1992ApJ...397L..59C,1995ApJ...440L..29C,1997ApJ...481..500C,1999ApJ...521..906A,2005ApJ...630..573A,2015ApJ...809..104A}. This code solves the equations of charge and population conservation coupled to the equations of radiation hydrodynamics in a field-aligned (1D) geometry. RADYN has been coupled with a Fokker-Planck particle transport code, called FP \citep{2020ApJ...902...16A}, which models the transport of nonthermal particles injected at the top of flare loops. FP predicts how nonthermal particles transfer energy and momentum to the ambient plasma. These become source terms in RADYN's conservation equations. RADYN+FP has been widely used to study energy transport during solar flares \citep[e.g.,][and references therein]{2021ApJ...912..153K,2022ApJ...931...60A,2023A&A...673A.150C,2024ApJ...977..246E,2024ApJ...969..121K,2024ApJ...970...21K}. 

As input to RADYN for this flare, we used the thermal and nonthermal parameters provided in Figures 6 and 7 of \cite{2022ApJ...936...85SSellersMilliganMcAteerApJ2022} as determined from RHESSI spectral fitting. We assumed an isotropic pitch-angle distribution of the injected nonthermal electrons.  Based on RHESSI images showing two prominent bright sources interpreted as footpoints, we injected all the impulsive phase electrons into a single loop joining these footpoints. The many loops comprising a flare arcade that appear in EUV images later were presumably heated by some other process related to the X-ray emission seen after the impulsive phase at energies up to the 25 - 50 keV band and shown in Figure \ref{fig: SOL2014-10-22-1330to1445}.

In addition, we assumed a starting density in the loop of $4 \times 10^9$~cm$^{-3}$ and a cross-sectional area, summed over both loop footpoints, of $3 \times 10^{17}$~cm$^2$. The loop length was taken to be 134~Mm~=~1.34~$10^{10}$~cm as determined by Sellers (private communication) from the HXR footpoint separation assuming a semicircular loop. This gives a loop volume of $V =2 \times 10^{27}$~cm$^3$.

The simulations were done for the period from the start of the increase in the 25-50~keV HXR emission at 14:04:40 UT and extended to 14:15 UT, well beyond the end of the 50 - 100 keV emission. The results are shown in the following figures.

Figure \ref{fig:Energies}(left) shows the total plasma thermal energies as functions of time determined from GOES and RHESSI data for comparison with the RADYN predictions. 
The GOES thermal energy is derived from the relation - $3 k_b T \sqrt{EM \times V}$ - where $T$ and $EM$ are the temperature and emission measure, respectively, determined from an isothermal fit to the measured background-subtracted and RADYN-predicted GOES fluxes using the technique provided by \cite{2005SoPh..227..231W} and implemented in the SSW IDL GOES Workbench \citep{Zarro2020goes}. The RHESSI thermal energy is determined from the assumed DEM in the form of a power-law as a function of temperature above 12.8 MK with the parameters of the multitherm$\_$pow function used by \cite{2022ApJ...936...85SSellersMilliganMcAteerApJ2022}. The RADYN thermal energy derived from the simulation is integrated over all temperatures with the preflare energy subtracted. 

Also shown in Figure \ref{fig:Energies}(left) labeled ``RHESSI Nonthermal'' is the cumulative integrated power in electrons determined from the RHESSI thick2\_vnorm fit parameters. This nonthermal energy rises significantly above the thermal energies after the peak in HXR emission at $\sim$14:06:45 UT. This is to be expected since the energetic electrons must provide other energies besides just the plasma thermal energy. These include the kinetic energy of the upflowing plasma and the radiative losses from the heated plasma. All of these are included in the RADYN simulations and can be separately determined.

GOES and RHESSI thermal energies before 14:04:40 UT shown in Figure \ref{fig: SOL2014-10-22-1330to1445} indicate that heating began prior to the detection of nonthermal emissions.  Until 14:05:28 UT, rising GOES and RHESSI thermal energies shown in Figure \ref{fig:Energies}(right) exceed the nonthermal power, indicating heating mechanisms besides nonthermal electrons. This heating is missing from the RADYN model, since its flare heating is powered just by the injection of nonthermal electrons into the loop model. Its predicted thermal energy is therefore correspondingly less than observed by RHESSI and GOES. The nonthermal power peaks in the interval 14:06:24 -- 14:06:40 UT. By 14:08:32 UT, the nonthermal power has decreased, becoming less than the radiative losses, and the RADYN loop begins to cool, i.e. the RADYN thermal power goes negative in Figure \ref{fig:Energies}(right). The GOES and RHESSI thermal time derivatives remain positive, even after the cessation of the nonthermal power, indicating continued energy release and additional heating, independent of electron acceleration. Because the RADYN model does not include this, its predicted cooling time is much faster than observed \citep[see also][]{2013ApJ...778...68R}. This more rapid fall off is a manifestation of the problem with all such simulations as pointed out by \cite{2017ApJ...851....4R}.

Note that the good agreement between the GOES and RHESSI thermal energies was reached by setting a lower limit of 12.8 MK (1.1 keV) on the power-law function of temperature (see Figure \ref{fig:DEMvT}) instead of 5.8 MK (0.5 keV) used by \cite{2022ApJ...936...85SSellersMilliganMcAteerApJ2022} for the DEM. The high X-ray fluxes below 10 keV if the power law were extended down to a temperature of 0.5 keV would not be consistent with the GOES fluxes measured at that time. Both the RHESSI thin and thick attenuators were in place above the germanium detectors (attenuator state 3) during and after the HXR peak (after $\sim$14:05:30 UT, see Figure \ref{fig: SOL2014-10-22-1400to1418}) so that the lower energy limit was at $\sim$6~keV. This means that RHESSI was not sensitive to emission from plasma at temperatures much below 10 MK.


Figure \ref{fig:DEMvT} shows the DEM computed by RADYN for temperatures above 1 MK at the time of the HXR peak for comparison with the power law in temperature obtained from a fit to the RHESSI count-rate spectrum at the same time by \cite{2022ApJ...936...85SSellersMilliganMcAteerApJ2022} but with a lower limit of 12.8 MK to agree with the measured GOES fluxes. Also shown in Figure \ref{fig:DEMvT} is the DEM between 1 and 30 MK derived using combined AIA and RHESSI flare data, following the method described by \cite{2026SPD....5710758IInglisAllredSPD2026} and using the DEM inversion code introduced by \cite{2012A&A...539A.146HHannahKontarA&A2012}. 

To compute the joint AIA and RHESSI DEM, RHESSI data were acquired from the RHESSI Mission Archive\footnote{\url{https://hesperia.gsfc.nasa.gov/rhessi3/mission-archive/}}, where previously generated high resolution flare spectra and response files are available for many large flares observed during RHESSI operations. For this analysis, Detector 1 spectra were used. In parallel, AIA data at 12s cadence in the six optically thin EUV channels, 94~\AA, 131~\AA, 171~\AA, 193~\AA, 211~\AA, and 335~\AA\ were acquired. The RHESSI data were background-subtracted and organized into 12s time bins in order to match the AIA cadence. For the joint DEM analysis, we construct four RHESSI energy bins; 6 - 7 keV, 7 - 8 keV, 8 - 9 keV, and 9 - 10 keV, which were assumed to correspond to thermal emission during this flare. Using the provided RHESSI response functions, we calculate the RHESSI response as a function of energy bin and plasma temperature T for each possible attenuator state. To prepare the AIA data, a sub-region of the image was extracted that fully contains the bright flare structure. The area of this sub-region was $3.2 \times 10^{20} $cm$^{2}$. For each wavelength and image frame, the flux was extracted from this entire sub-region, plus the flux from any additional saturated pixels bleeding outside of this region. Using the flux from the 6 AIA channels and 4 RHESSI bins, the DEM was estimated using the regularization code provided by \cite{2012A&A...539A.146HHannahKontarA&A2012}. Intervals containing a RHESSI attenuator state change were ignored. The final result is a time dependent flare DEM solution constrained at both low and high temperatures to the range from 1 to 30 MK.

Note the general agreement in Figure \ref{fig:DEMvT} between the RHESSI and RADYN DEMs at temperatures above $\sim$30~MK but there is an increasing discrepancy at lower temperatures. The DEM derived from AIA + RHESSI data may be consistent with the analysis of RHESSI spectra alone, but it too is significantly higher than the RADYN DEM at all temperatures below 30 MK. These differences suggest that additional heating takes place from a different source other than the nonthermal electrons that is included in the RADYN model (e.g., from ions accelerated as a result of the reconnection process \cite{2012SSRv..172..227D}, or soft-spectrum electron fluxes). Further work is required to verify the differences in these DEM estimations by evaluating their uncertainties and by examining their evolutions with time during and after the impulsive phase.

\begin{figure}
    \centering
\plottwo{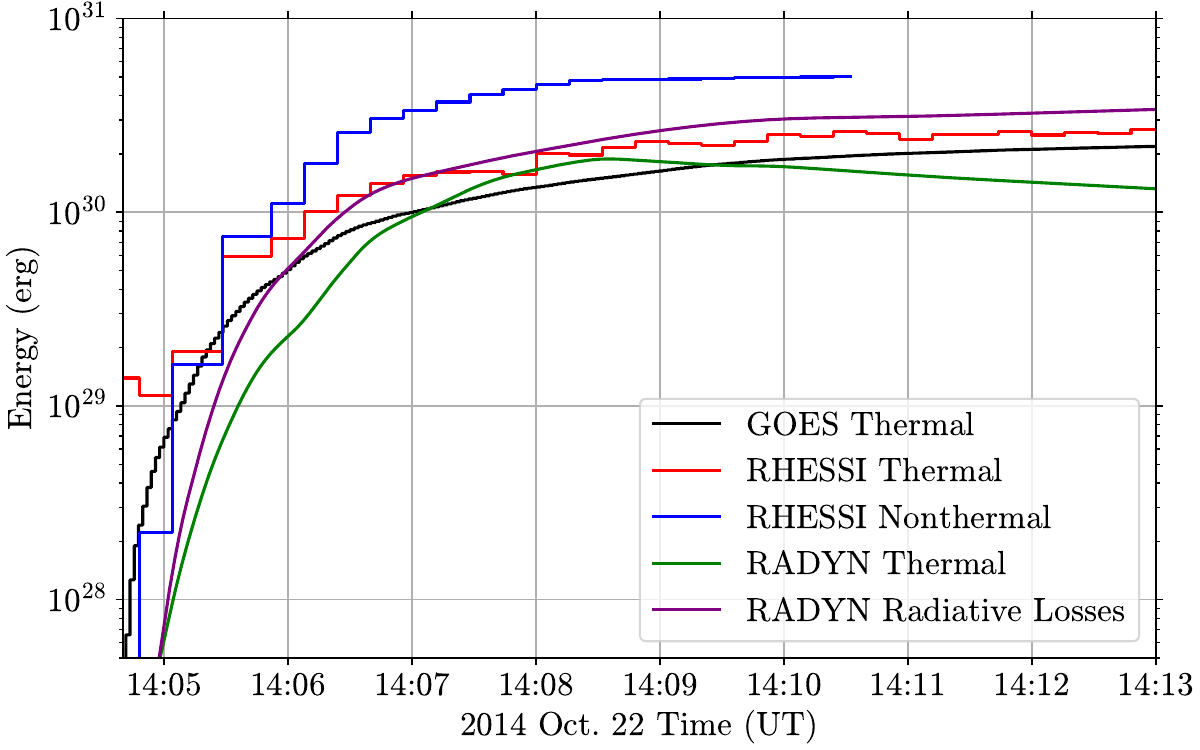}{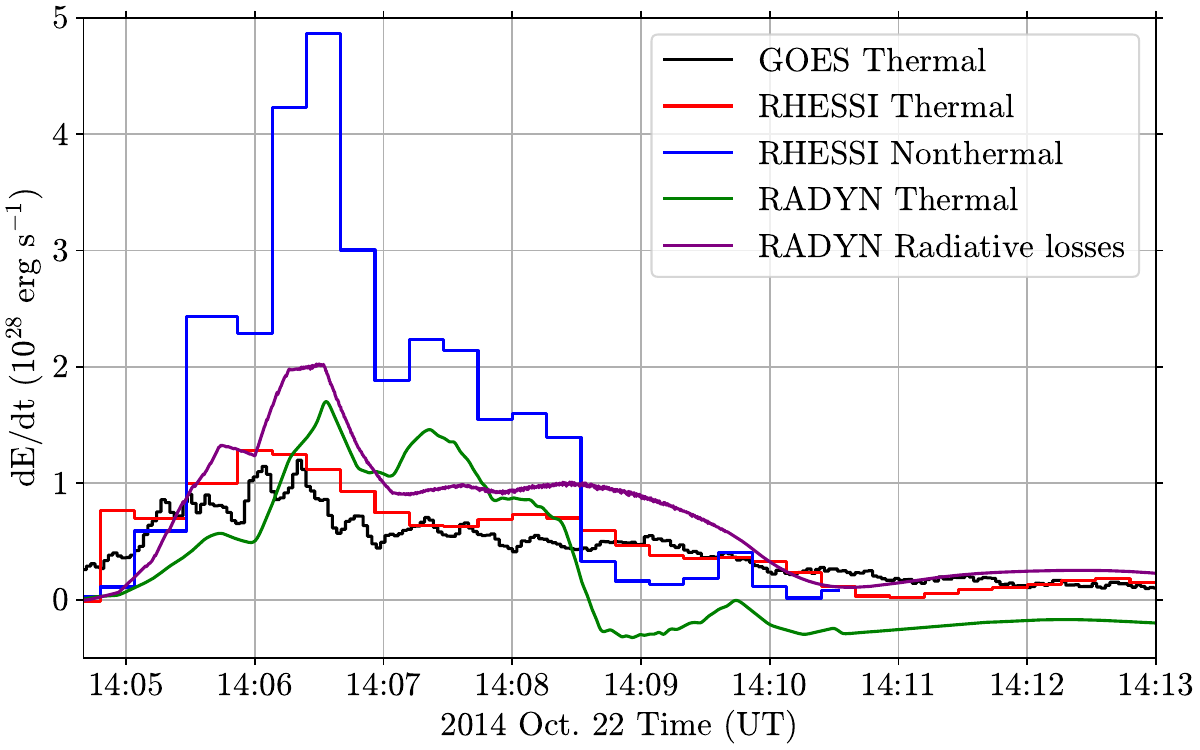}
   \caption{(Left) Thermal energies derived from GOES data and from RHESSI measurements (integrated above a temperature of 12.5 MK - see text) and RADYN simulations. Also shown are the time integral of the nonthermal energy in accelerated electrons derived from RHESSI spectral analysis and the radiative losses derived from the RADYN simulations. All the RHESSI results were obtained from \cite{2022ApJ...936...85SSellersMilliganMcAteerApJ2022}. (Right) Time derivatives of the energies in the left panel.}
   \label{fig:Energies}
\end{figure}

\begin{figure}
    \centering
   \includegraphics
   [width=0.5\textwidth]
   {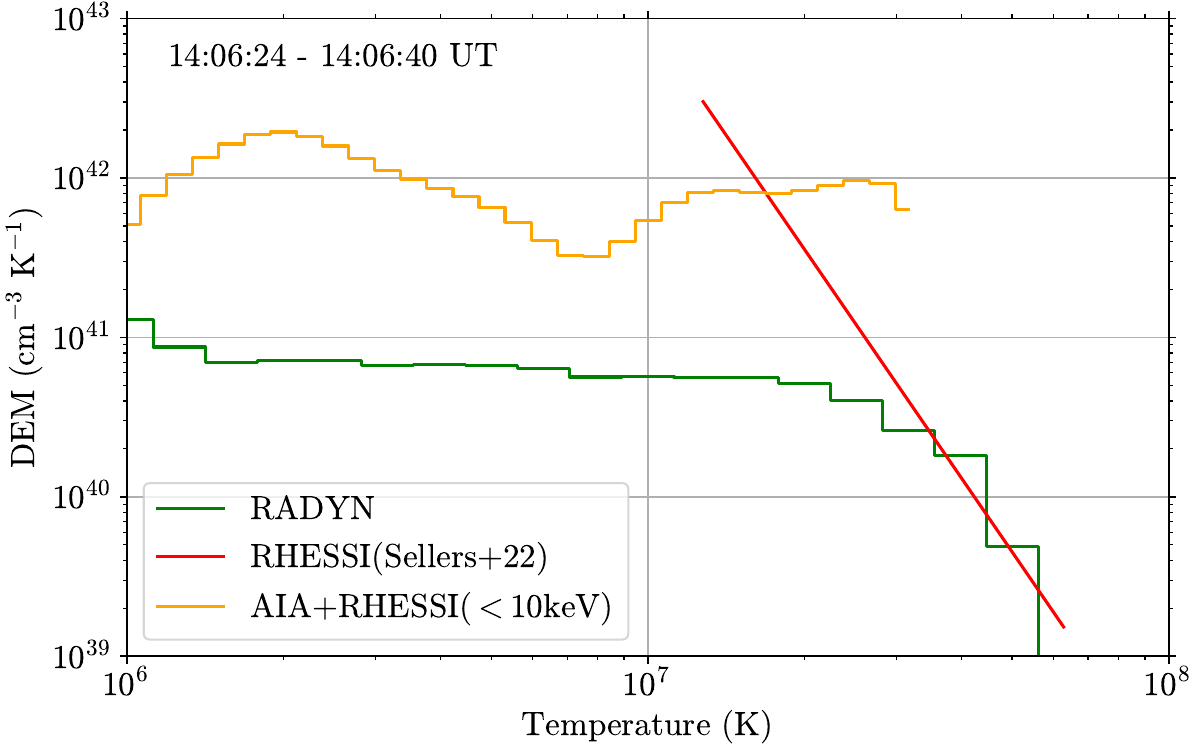}
\caption{RADYN-derived DEM (green), the power-law DEM function of temperature (red) fitted to the RHESSI spectrum at the time of the peak nonthermal power 14:06:24--14:06:40~UT, - and AIA+RHESSI (6-10~keV) derived DEM at 14:06:47 UT (orange). Note that the power-law function is shown extending down to a temperature of 12.8 MK (1.1 keV) to agree with the measured GOES fluxes at that time, not to the 5.8 MK (0.5 keV) fixed minimum plasma temperature used by \cite{2022ApJ...936...85SSellersMilliganMcAteerApJ2022}.}
   \label{fig:DEMvT}
\end{figure}

\begin{figure}
    \centering
\plottwo{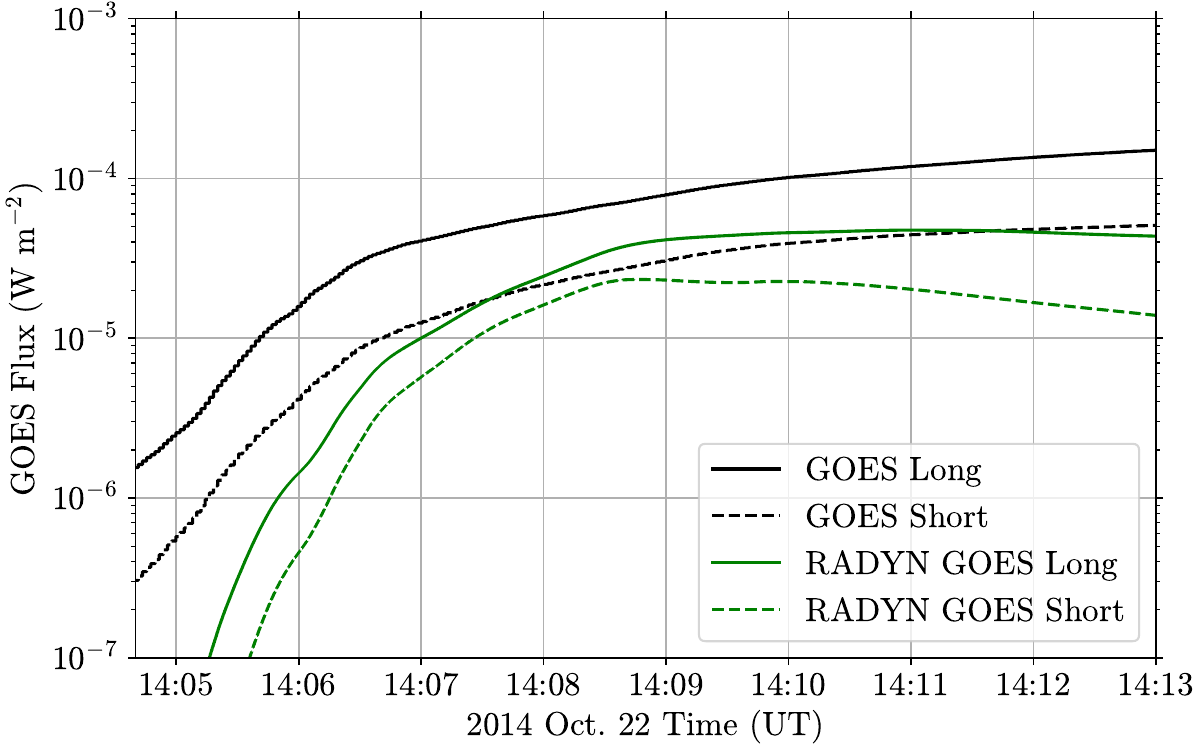}{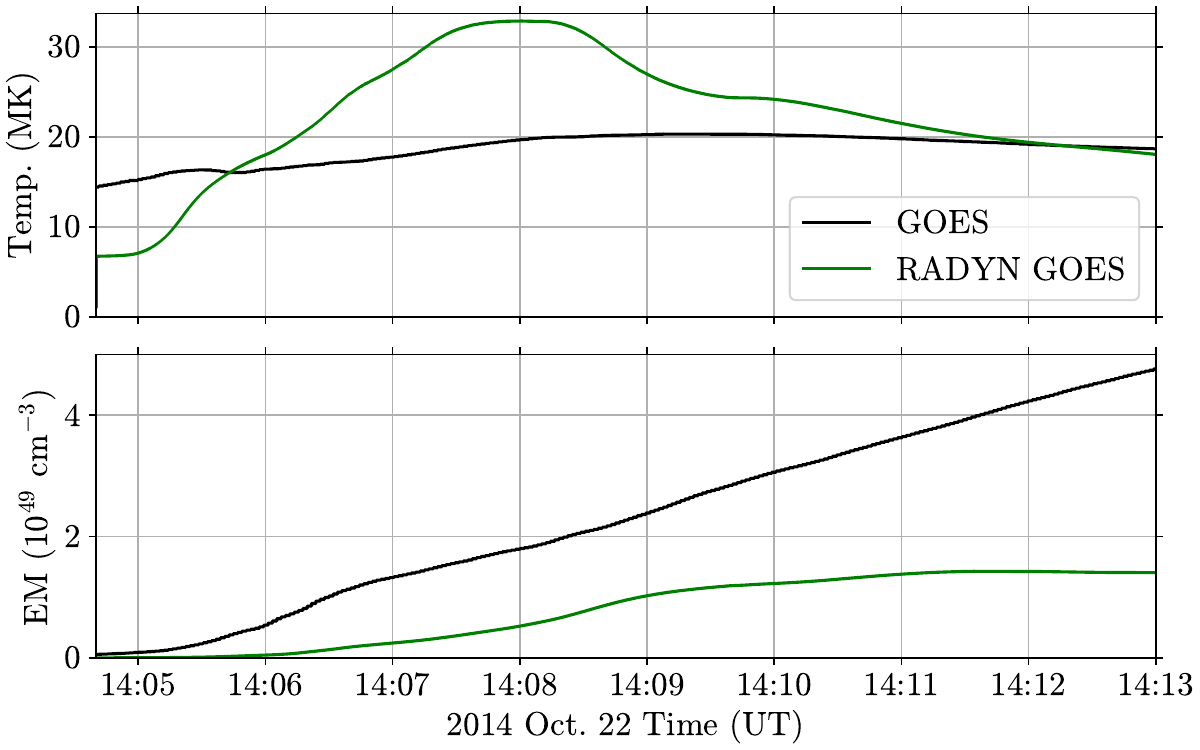}
   \caption{(Left) Measured and RADYN-predicted GOES fluxes in the long  and short wavelength ranges. (Right) GOES and RADYN GOES temperatures (top) and emission measures (bottom) plotted as functions of time through the impulsive phase of SOL2014-10-22T14:02.}
   \label{fig:GOESLC}
\end{figure}

Comparisons of background-subtracted light curves observed in the GOES long (1 - 8 $\text{\AA}$) and short (0.5 - 4 $\text{\AA}$) channels with RADYN predictions are shown in left panel of Figure~\ref{fig:GOESLC}(left). The RADYN predictions were calculated using the SSW IDL routine GOES\_FLUXES assuming CHIANTI coronal abundances. Figure~\ref{fig:GOESLC}(right)  shows fitted temperatures and emission measures from the background-subtracted measured and RADYN-predicted GOES fluxes  calculated with the same isothermal technique used for Figure \ref{fig:Energies}. At 14:04:40~UT (the first time bin of the \citet{2022ApJ...936...85SSellersMilliganMcAteerApJ2022} analysis used for the RADYN simulation), the GOES temperature is already at 14~MK with an emission measure of $6 \times 10^{47}$ cm$^{-3}$. The RADYN GOES fluxes increase as chromospheric evaporation fills the loop, but since RADYN's DEM in the range 12--20~MK is an order of magnitude smaller than that determined from RHESSI data (Figure~\ref{fig:DEMvT}), the fluxes and fitted emission measure are also smaller. The highest GOES temperature derived from the RADYN simulation is 33~MK (see Figure \ref{fig:GOESLC}) compared to 20 MK derived from the GOES flux measurements. 

\begin{figure}
    \centering
  \plottwo{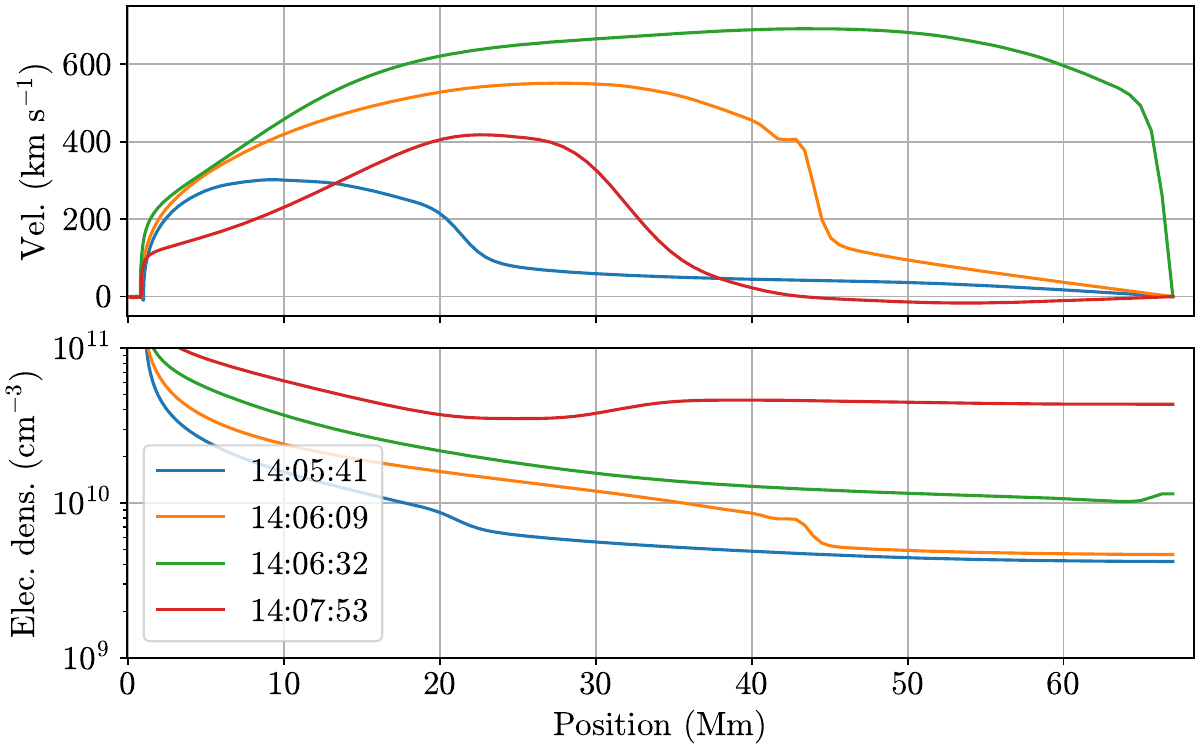}{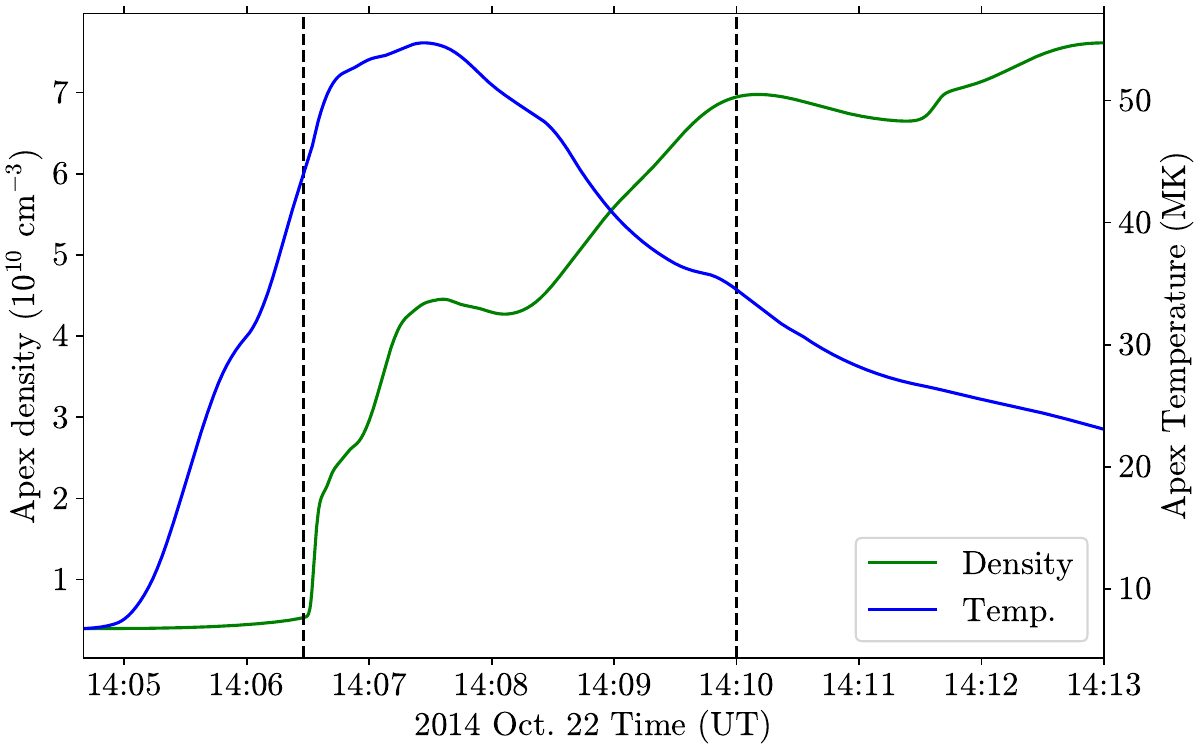}
\caption{(Left) RADYN predicted plasma velocity and density plotted as a function of position along the loop from the photosphere at 0 Mm to the loop top at 67 Mm. The four curves are for two times on the rise, one near the peak of the 50 - 100 keV emission, and one when the plasma wave is halfway back down to the footpoints. Note that the first part of the upflowing plasma reaches the loop top at the third time, 14:06:32 UT, close to the time of the HXR peak shown in Figures \ref{fig: SOL2014-10-22-1330to1445} and \ref{fig: SOL2014-10-22-1400to1418}.
(Right) Density and temperature of the plasma at the top of the loop as a function of time. The two vertical lines show the time when the first of the upflowing plasma reaches the top of the loop and the later time when the plasma front has dropped halfway back down the loop towards the footpoint.
}
\label{fig:vandden}
\end{figure}

Figure~\ref{fig:vandden}(left) shows the bulk plasma velocity (top) and electron density (bottom) as functions of position along the loop from zero in the photosphere to 67~Mm at the top of the loop. Plots are shown for four times corresponding to when the initial chromospheric evaporation front reaches a distance of $1/3$, $2/3$, and the full loop half-length, and when it is reflected back down to $\sim1/2$ of the loop half-length. The chromospheric plasma is initially moving into lower density plasma, so the speed increases as it moves higher, reaching a peak speed of 690 \kms. The velocity at the loop top is held to zero to mimic incoming waves from the far footpoint. The initial chromospheric evaporation front increases the coronal density by a factor of $\sim2.9$ (see Figure \ref{fig:vandden}(right), but the density continues to increase, reaching a factor of 11 by 14:07:36 UT and 19 by 14:13:00, the time when the last of the chromospheric evaporation might reach the loop top if the footpoint heating ended when the 50 - 100 keV emission ended at $\sim$14:10 UT.

\begin{figure}
    \centering
   \includegraphics
   [width=0.8\textwidth]
   {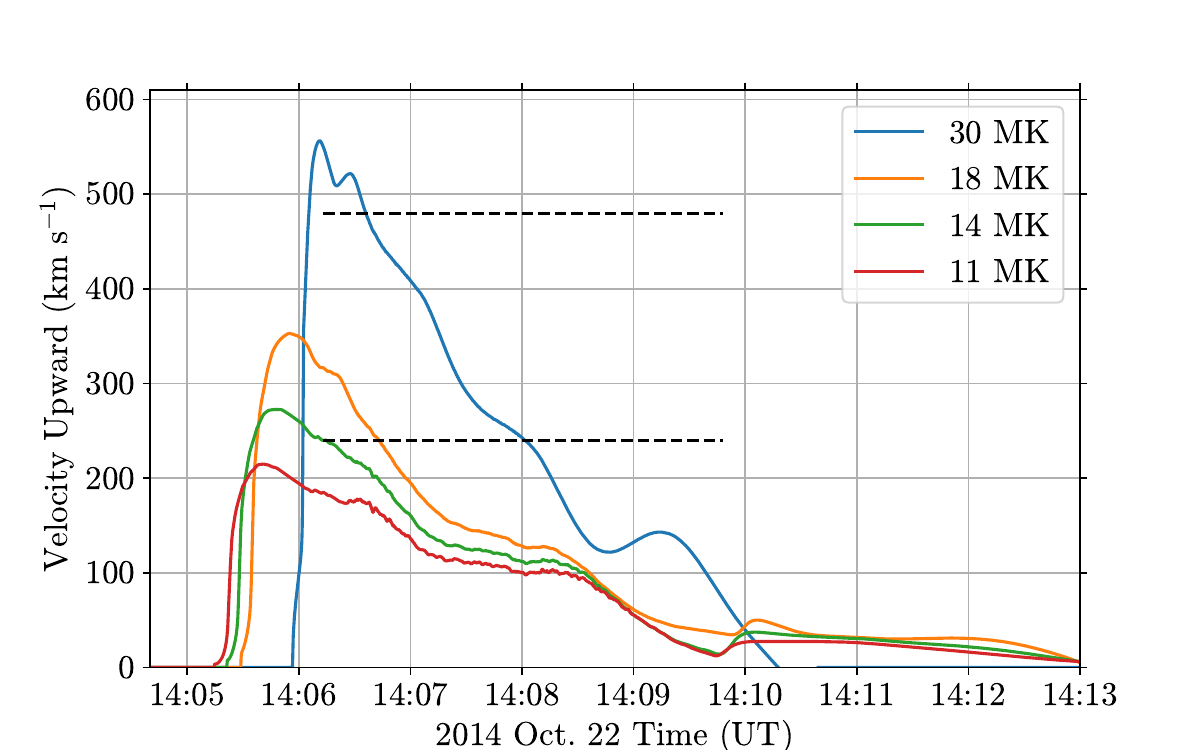}
\caption{RADYN-derived upflow velocities as functions of time for plasma at four temperatures - 18, 14, and 11 MK, the peaks of the formation temperatures for \ion{Fe}{24}, \ion{Fe}{23}, and \ion{Fe}{21}, respectively, and 30 MK. The dashed horizontal lines indicate the raster duration (214~s) and the peak magnitude of the blue shift (240 \kms) and blue wing enhancement (480 \kms) determined in the \ion{Fe}{24} line ($\lambda$192.026~$\text{\AA}$) by \citet{2022ApJ...936...85SSellersMilliganMcAteerApJ2022}.}
   \label{fig:blueshifts}
\end{figure}

Chromospheric evaporation upflows were observed as Doppler blue wings and blue shifts in several EUV lines observed by the Hinode EUV Imaging Spectrometer (EIS; \cite{2007SoPh..243...19CCulhaneHarraJamesSoPh2007}) and FUV lines observed by IRIS as reported by \cite{2022ApJ...936...85SSellersMilliganMcAteerApJ2022}. As a simple comparison, in Figure~\ref{fig:blueshifts} we plot the upward velocities as functions of time for plasma at four temperatures: 18, 14, and 11 MK, the peaks of the \ion{Fe}{24}, \ion{Fe}{23}, and \ion{Fe}{21} formation temperatures, respectively, and 30 MK to show the highest velocities. During the 131.1~s EIS raster starting at 14:06:13~UT, \cite{2022ApJ...936...85SSellersMilliganMcAteerApJ2022} determined velocities to be as high as 240 \kms\ from the blue shift of the \ion{Fe}{24} line ($\lambda$192.026~$\text{\AA}$) and as high as 480 \kms\ from the blue wing enhancement of the same line. These and the duration of the raster are indicated as dashed horizontal lines in this figure.

\section{Discussion}

We have re-examined the results presented by \cite{2026ApJ...999...27P} that showed a relation between the loop length (L) and the time delay between the HXR and SXR peaks ($\Delta$t). We suggest that their results and other manifestations of the Neupert Effect imply that, for many flares, the end of the nonthermal HXR emission occurs when the upflowing chromospheric plasma reaches the top of the loop or loops. If that is where the particle acceleration region is located, then it would be reasonable to expect that the sudden increase in density could quench the acceleration process and end the production of nonthermal HXRs.

We present the evidence for this quenching scenario in the X-ray observations of the X1.6 flare, SOL2014-10-22T14:02 (Figures \ref{fig: SOL2014-10-22-1330to1445} and \ref{fig: SOL2014-10-22-1400to1418}). This was the event studied by \cite{2026ApJ...999...27P} with the longest loop length and the longest time between the HXR and SXR peaks.

We were guided in the interpretation of this event by RADYN simulations of the electron beam interactions and subsequent plasma heating and transport. This simulation used the results of RHESSI spectral analysis reported by \cite{2022ApJ...936...85SSellersMilliganMcAteerApJ2022}. It shows that the heated chromospheric plasma starts to rise when the 25 - 50 keV HXR emission begins at $\sim$14:04:00 UT. The plasma front arrives at the loop top, the presumed acceleration site, at the time of the HXR peak at 14:06:28 UT (148~s later), giving it an average upward velocity of (134~x~1000/2)/148~=~$\sim$453~\kms, based on the loop length of 134 Mm derived from the RHESSI-measured footpoint separation (Sellers, private communication). This plasma increases the density in the acceleration region initially by a factor of $\sim$3 and increasing to a factor of $>10$. This gradually quenches the acceleration of electrons until the end of the 50 - 100 keV HXR emission at $\sim$14:10 UT. This scenario is consistent with blue shifts and blue wing emission of Fe~XXIV lines measured with Hinode/EIS and reported by \cite{2022ApJ...936...85SSellersMilliganMcAteerApJ2022}. They show that this provides evidence of plasma upflows with velocities of up to 480 \kms\ during the impulsive phase prior to 14:10 UT but not after that time.

\cite{2022ApJ...936...85SSellersMilliganMcAteerApJ2022} also show that the measured RHESSI spectrum after 14:10 UT is consistent with thermal emission from a plasma with a DEM that is a power law in temperature extending up to 70 MK. There is no requirement for any nonthermal power-law emission at energies above $\sim$50 keV, suggesting that acceleration to higher energies had ended. However, continued nonthermal bremsstrahlung from a steep electron spectrum could also fit the measured spectrum. Thus, either no further electron acceleration took place, and plasma heating continued by some other mechanism, or the heating was produced by electrons accelerated with a steep nonthermal spectrum. (\cite{2024MNRAS.532.3120H} describe a flare - SOL2024-03-10T12:15 - interpreted in that way.) In either case, it is plausible that the nature of the acceleration was changed by the arrival of the hot plasma at the top of the loop producing the main HXR burst. 


This concept of acceleration quenching by upflowing chromospheric plasma has been previously explored by \cite{2009ApJ...702.1553L} and \cite{2012AAS...22020419L}. They present a self-consistent combined Fokker–Planck modeling of particle acceleration and hydrodynamic simulation of flare plasma transport. They used the spectrum of injected electrons provided by the stochastic acceleration model, which has a smooth transition from a quasi-thermal background at low energies to a nonthermal tail at high energies. The energy and spatial distributions of energetic electrons and bremsstrahlung photons show the changing density distribution caused by chromospheric evaporation. In particular, the density jump at the evaporation front gives rise to enhanced emission, which, in principle, can be imaged by X-ray telescopes. This model can be applied to investigate a variety of high-energy processes in solar, space, and astrophysical plasmas.

\section{Conclusion}

We believe that the evidence for particle acceleration quenching is strong for the four flares we have analyzed in detail. This result lends further support for the commonly held idea that the impulsive-phase energy release does occur in the corona, the basic mechanism of the thick-target model. If quenching is actually taking place, then it follows that it is likely to be the explanation for the softening of the HXR spectrum that is ubiquitously observed for many flares after the peak of the HXR emission. In this case, the nearly symmetric soft-hard-soft pattern of HXR bursts \citep[e.g.][Fig.~6]{1985SoPh..100..465D} would require some other explanation. Our comparisons with RADYN simulations show that quenching time scales are much shorter than those required to explain the very clear correlation that \cite{2026ApJ...999...27P} find between L and $\Delta$t. That correlation needs a different physical mechanism.

Also, if quenching is actually taking place, then the upflowing chromospheric plasma must have access to the acceleration region while acceleration is still taking place. One possible difficulty for the quenching idea was pointed out by \cite{2011ApJ...740...73L}. If the energy release mechanism is by magnetic reconnection whereby a single field line (or vanishingly thin flux tube) reconnects once in a single instant, then the acceleration may not persist long enough on that field line to interact with the upflowing chromospheric plasma.  However, 
the stochastic acceleration used by \cite{2009ApJ...702.1553L,2012AAS...22020419L} could take place in a region accessible to the upflowing plasma, depending on the nature of the turbulence. Similarly, the Fermi acceleration in the turbulence at the termination shock envisioned by \cite{2024ApJ...971...85C} would result in electrons in a magnetic bottle or trap at the loop tops, readily accessible by the upflowing plasma. Note also that particle acceleration in magnetic islands in the current sheet as proposed by \cite{2006Natur.443..553D} may also have access, if the island geometry is interpreted as the 2D cross-section of a flux rope anchored in the chromosphere. Finally, we note that \cite{2008ApJ...675.1645F} suggested that substantial particle acceleration may occur near the footpoint regions, as in the case of the terrestrial aurora. In this case a similar quenching action would be required to suppress the generation of Alfv{\'e}nic wave energy.

Further work is ongoing with more detailed analysis on the events studied here. In particular, searches for evidence of plasma upflows in AIA and RHESSI SXR images are being made to augment the EUV blue-shift results. A detailed evaluation of the different methods of determining the DEM as a function of time using AIA, GOES, and RHESSI data will be carried out with emphasis on evaluating their uncertainties and extending them to as high as 60 MK suggested by both the RHESSI fits and the RADYN predictions. The different results should help to determine what fraction of the released energy goes into the nonthermal electrons. Other flares will also be examined including those accompanied by CMEs and those showing an SHH spectral evolution to see to what extent they are also consistent with a quenching scenario.

\begin{acknowledgements}
JCA acknowledges support from the Heliophysics Guest Investigator, Heliophysics Supporting Research, and Heliophysics Theory, Modeling, and Simulations Programs.
HSH thanks the University of Glasgow for hospitality.
ARI acknowledges support from NASA grant 80NSSC24K0557 for the development of joint AIA and RHESSI DEM estimation.

\end{acknowledgements}

\appendix

\section{SOL2014-10-22T01:16}
\label{sec: SOL2014-10-22T01:16}

\begin{figure}
    \centering
  \includegraphics[width=0.7\textwidth, 
  angle = 0, trim = 0 0 0 0]
  {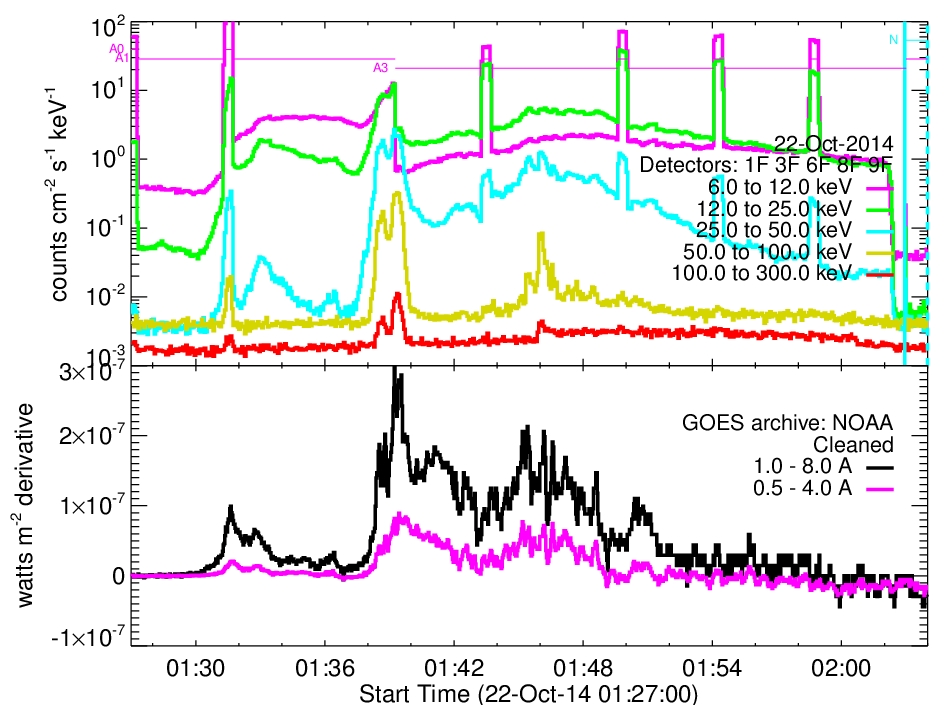}
   \caption{Same format as Figure \ref{fig: SOL2014-10-22-1400to1418} showing the RHESSI lightcurves and the GOES time-derivative light curves for SOL2014-10-22T01:16. The HXR peak of interest starts in the 25-50 keV energy bin at 01:37:26, peaks at 01:39:22, and ends in the 50 - 100 keV bin at 01:40:03 UT. The GOES SXR peak is at 01:59:30 UT. Note the peak in the GOES 1 - 8 \r{AA} derivative curve at 01:41:10 UT that is not accompanied by a coincident HXR peak.} 
  \label{fig: SOL2014-10-22T0127to0204}
\end{figure}

This section shows the light curves in Figure \ref{fig: SOL2014-10-22T0127to0204} used to determine the HXR start, peak, and end times listed in Table \ref{tbl:highDt_flares} for the M6.5 event on 22 October 2014 peaking in SXRs at 01:59:04 UT.

\section{SOL2013-04-11T06:55}
\label{sec: SOL2013-04-11T06:55}

\begin{figure}
    \centering
  \includegraphics[width=0.7\textwidth, 
  angle = 0, trim = 0 0 0 0]
  		{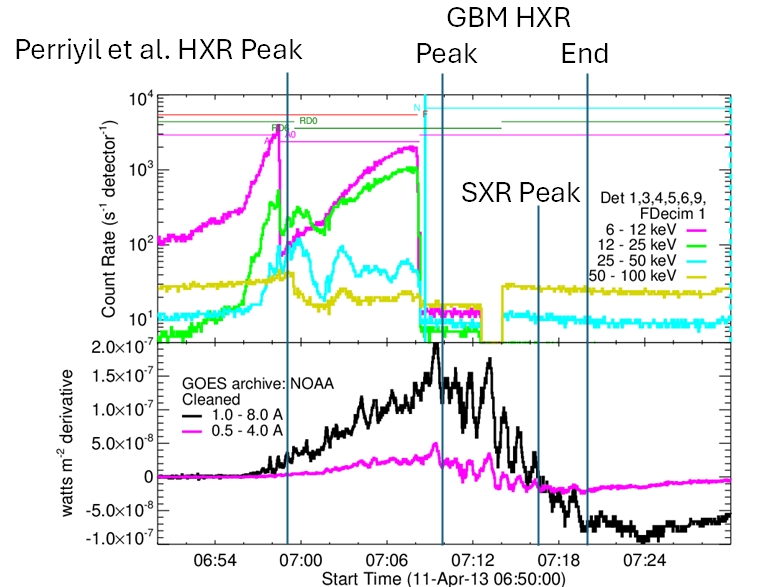}
   \caption{Same format as Figure \ref{fig: SOL2014-10-22-1400to1418} showing RHESSI light curves and GOES time derivatives for SOL2013-04-11T06:55. The HXR and SXR peak times used by \cite{2026ApJ...999...27P} are shown along with the 50 - 100 keV HXR peak and end times determined from the GBM ligt curves.  Note that RHESSI went into night at 07:10 UT and so missed the HXR peak of this event.} 
  \label{fig: SOL2013-04-11-0655}
\end{figure}

This section shows the light curves in Figure \ref{fig: SOL2013-04-11-0655} used to determine the HXR start, peak, and end times for the M6.5 event on 11 April 2913 peaking in SXRs at 07:16:32 UT. RHESSI went into night before the peak of this event. Fermi/GBM lightcurves show that the 50 - 100 keV emission peaked at 07:10 UT in near coincidence with the GOES time derivative and ended at 07:20 UT, some four minutes after the SXR peak at 07:16 UT. Thus, the time for the HXR peak used by \cite{2026ApJ...999...27P} is incorrect. 

\section{SOL2014-09-28T02:39}
\label{sec: SOL2014-09-28T02:39}

\begin{figure}
    \centering \includegraphics[width=0.7\textwidth, 
  angle = 00, trim = 0 0 0 0]
  {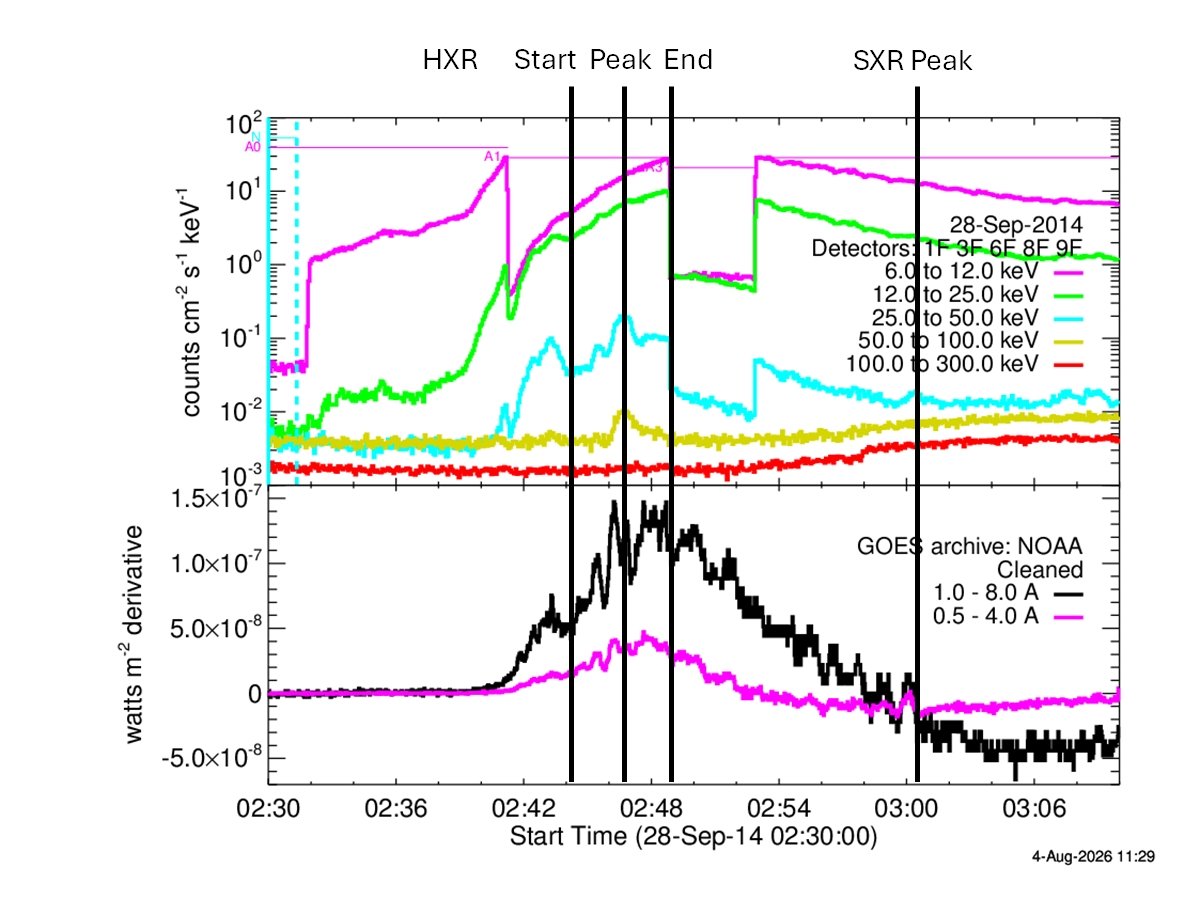}
   \caption{Same format as Figure \ref{fig: SOL2014-10-22-1400to1418} showing RHESSI light curves and GOES time derivatives used to determined the HXR start, peak, and end times, and the SXR peak time for SOL2014-09-28T02:39. } 
  \label{fig: SOL2014-09-28T02:39}
\end{figure}

This section shows the light curves in Figure \ref{fig: SOL2014-09-28T02:39} used to determine the HXR start, peak, and end times listed in Table \ref{tbl:highDt_flares} for the M5.1 event on 28 September 2014 peaking in SXRs at 02:58:42 UT. Note the double peak in the 25 - 50 keV light curve, possibly from different footpoints. This complicates the determination of the start time of the upflowing plasma in the loop that produced the peak in the 50 - 100 keV emission. We have arbitrarily chosen to use the indicated time after the first peak as the start time for determining the value of $\Delta$t$_1$ to plot in Figure \ref{Fig4revised}.

\section{SOL2014-10-24T21:07}
\label{sec:SOL2014-10-24T21:07}

\begin{figure}
    \centering
  \includegraphics[width=0.7\textwidth, 
  angle = 0, trim = 0 0 0 0]
  		{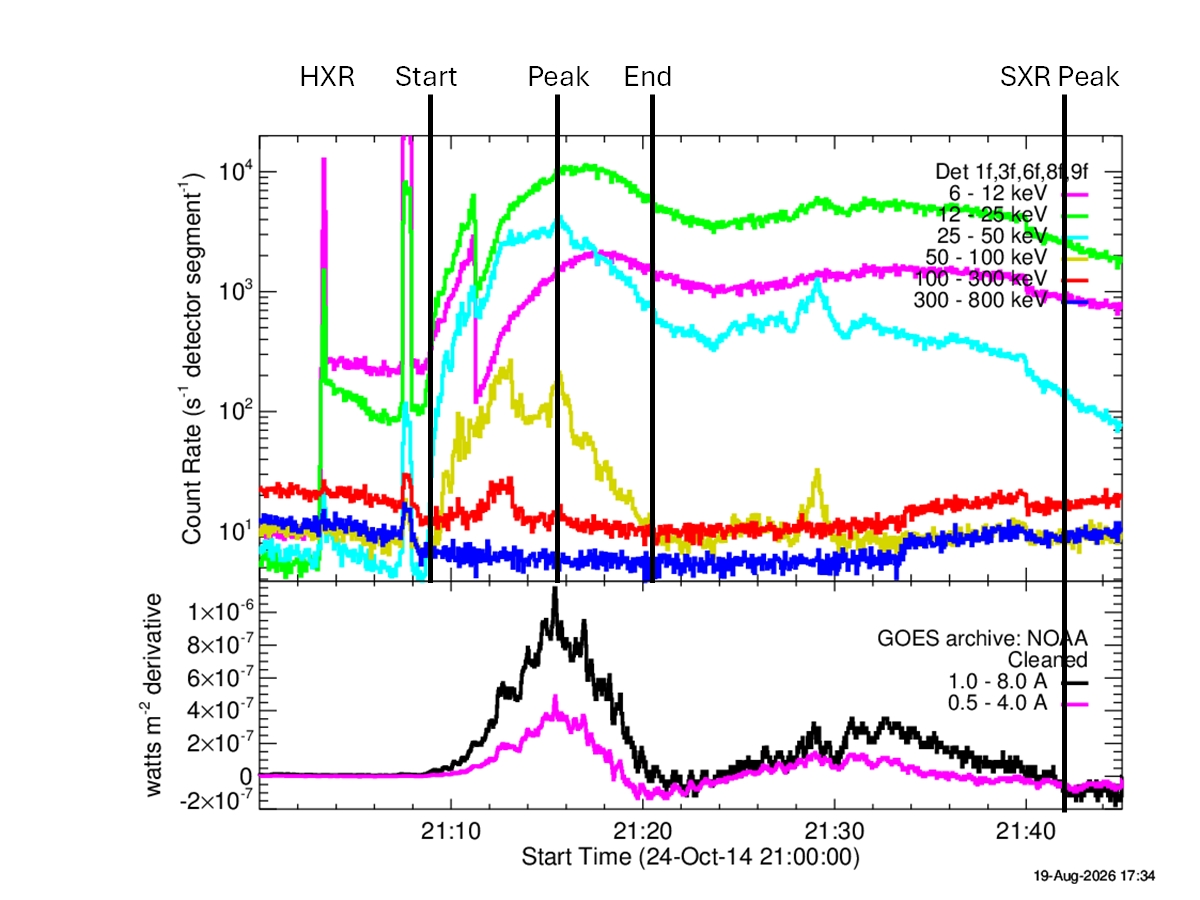}
   \caption{RHESSI light curves and GOES time derivatives for SOL2014-10-24T21:07 showing the HXR start, peak, and end times used for determining the $\Delta$t and velocity values given in Table \ref{tbl:highDt_flares}. Also shown is the SXR peak time used by \cite{2026ApJ...999...27P} determined when the time derivative goes to zero.} 
  \label{fig: SOL2014-10-24T21:07}
\end{figure}

This section shows the light curves in Figure \ref{fig: SOL2014-10-24T21:07} used to determine the HXR 50 - 100 keV start, peak, and end times listed in Table \ref{tbl:highDt_flares} for the X3.1 event on 24 October 2014 peaking in SXRs at 21:40:47 UT.

\section{SOL2015-06-22T17:39}
\label{sec: SOL2015-06-22T17:39}

Neither RHESSI nor GBM coverage for this M6.5 event was adequate for determining the HXR start, peak, or end times. Consequently, this event was not included in further analysis and no values of $\Delta$t$_1$ or $\Delta$t$_2$ are given in Table \ref{tbl:highDt_flares} or shown in Figure \ref{Fig4revised}.



\clearpage

\bibliography{Self-terminatingFlares, blueshifts, Neupert}
\bibliographystyle{aasjournalv7}




\end{document}